\documentclass[conference]{IEEEtran}
\AtBeginDocument{%
  }
\usepackage{algorithm}
\usepackage{algpseudocode}
\usepackage{graphicx}
\usepackage{amsmath,amssymb}
\usepackage{booktabs}
\usepackage[table]{xcolor}
\usepackage{array,tikz}
\usepackage{multirow} 

\usepackage{textcomp}
\definecolor{ourcol}{RGB}{237,244,250}
\definecolor{groupcol}{RGB}{237,239,242}
\newcommand{\paperTableStyle}{%
  \normalfont\fontsize{9}{10}\selectfont
  \setlength{\tabcolsep}{4pt}%
  \renewcommand{\arraystretch}{1.18}%
  \setlength{\heavyrulewidth}{0.6pt}%
  \setlength{\lightrulewidth}{0.35pt}%
  \setlength{\cmidrulewidth}{0.35pt}%
}

\newcommand{\dacrevise}[1]{#1} 
\usepackage{xurl}
\usepackage{hyperref}
\hypersetup{hidelinks}
\usepackage{silence}
\usepackage{subfig}
\newcommand{\sys}{AttestMoE}
\DeclareRobustCommand{\step}[1]{\tikz[baseline=(c.base)]\node[circle,fill=black!78,text=white,inner sep=0.4pt,minimum size=7pt,font=\fontsize{5.5}{5.5}\selectfont\bfseries](c){#1};}

\begin{document}

\title{\sys{}: Adaptive and Efficient Attestation Framework for Mixture-of-Experts LLMs}
\author{%
Ruisi Zhang\textsuperscript{1*$\dagger$} \quad
Yifei Zhao\textsuperscript{2*} \quad
Mengxin Zheng\textsuperscript{2} \quad
Farinaz Koushanfar\textsuperscript{1}\\[0.2em]
 \normalsize{\textsuperscript{1} UC San Diego} \quad
\normalsize{\textsuperscript{2} University of Central Florida}
}
\maketitle
\begingroup
\renewcommand{\thefootnote}{\fnsymbol{footnote}}
\footnotetext[1]{Both authors contributed equally to this research.}
\footnotetext[2]{Corresponding author: Ruisi Zhang (ruz032@ucsd.edu).}
\endgroup

\begin{abstract}
Co-designing mixture-of-experts large language models (MoE-LLMs) with \dacrevise{GPU-equipped edge platforms} 
can improve inference efficiency. However, it also raises intellectual property \dacrevise{(IP)} risks\dacrevise{, as} unauthorized models may be deployed on these vendor-optimized devices. 
This paper presents \sys{}, \dacrevise{an} attestation framework that protects vendors' IP \dacrevise{through periodic watermark verification}. \sys{}'s novelty lies in its optimization-based adaptive signature insertion to embed robust watermarks \dacrevise{into} each expert without degrading model fidelity, together with a system–algorithm co-design for efficient and secure on-device attestation.
\dacrevise{Results} demonstrate that \sys{} preserves model quality across MoE-LLMs, achieves 100\% attestation \dacrevise{pass} rates \dacrevise{on benign models}, efficiently verifies model origins with \dacrevise{2.7--20.3$\times$ higher inference throughput than TEE-based secure inference}, and \dacrevise{detects model replacement attacks.}
\end{abstract}

\section{Introduction}
Mixture-of-experts large language models (MoE-LLMs)~\cite{liu2024deepseek,comanici2025gemini,dai2024deepseekmoe} achieve \dacrevise{quality comparable} to dense LLMs while activating only a subset of experts per token, thus reducing the inference cost. This efficiency advantage has driven their adoption on edge devices in privacy-sensitive settings~\cite{qu2025mobile,montagna2024llm}\dacrevise{, including on-premises AI agents that run models locally (e.g., OpenClaw~\cite{openclaw})}.
Deploying these MoE-LLMs on \dacrevise{GPU-equipped edge platforms} often requires system–model co-design optimizations from device vendors, including memory and kernel optimization~\cite{eliseev2023fast,kamahori2025fiddler} \dacrevise{and} model pruning and quantization~\cite{huang2024mixture,chen2025eac,fu2025eaquant}. However, end users and third parties along the supply chain often have unrestricted access to the \dacrevise{edge} devices, making it possible to replace the pre-installed MoE-LLMs with unauthorized or tampered models. Such misuse \dacrevise{infringes} the hardware-level intellectual property (IP) of device vendors and requires measures to ensure model authenticity.

Prior efforts on hardware-level IP protection rely on attestation frameworks to verify model legitimacy for \dacrevise{deep neural networks (DNNs)}~\cite{chen2019deepattest} and dense LLMs~\cite{zhang2025attestllm}. These methods typically involve two stages: (i) offline watermarking, which embeds device-specific signatures into model parameters while preserving model quality, and (ii) online attestation, which verifies model integrity and origin within a trusted execution environment (TEE)~\cite{costan2016intel,pinto2019demystifying} before permitting execution in the rich execution environment (REE). However, applying such attestation approaches to MoE-LLMs poses new challenges. First, the \textbf{sparse and input-dependent routing} of MoE-LLMs \dacrevise{dispatches} different tokens to different experts. \dacrevise{Experts also differ in activation frequency and routing weights. Existing layer-level attestation does not explicitly account for this heterogeneous usage or allocate watermarking and verification budgets across experts.} 
Moreover, the \textbf{vast number of experts} substantially increases verification overhead\dacrevise{. Under limited verification resources, the framework must allocate \dacrevise{signature} bits and verification frequency per expert, while reducing \dacrevise{REE}--TEE transfer and verification costs.}

This paper introduces \sys, \dacrevise{an} attestation framework for on-device MoE-LLMs. \dacrevise{In the \textbf{Offline Watermarking} phase,} \sys{} first profiles each expert’s activation frequency and \dacrevise{routing weights}, and then adaptively allocates signature bits across experts so that performance-critical experts receive fewer bits to help preserve overall model quality.
Next, \sys{} embeds watermarks into each expert using an optimization-based algorithm with two objectives: (1) encoding the target signature, and (2) preserving model performance. 

In the \textbf{Online Attestation} phase, \sys{} periodically verifies the model during REE execution and \dacrevise{halts execution if the decoded signature does not match the device-specific one}.
\dacrevise{Performance-critical experts are verified more frequently.} \sys{} also overlaps \dacrevise{REE–TEE} data transfer with verification computation to enable pipelined verification across multiple experts. In addition, it uses tiled matrix multiplication to improve memory locality and reduce verification overhead.

In summary, our key contributions are as follows:

\begin{itemize}
    \item Introduction of \sys{}, an adaptive attestation framework for MoE-LLMs that protects the hardware-level IP of device vendors \dacrevise{through adaptive signature allocation and quantization-aware signature insertion}. 
    \item Co-optimization of algorithm and system to enable \dacrevise{sensitivity-aware expert sampling, ring-buffer communication--computation overlap, and cache-aware tiled verification for efficient \dacrevise{REE}--TEE attestation}.
    \item \dacrevise{Experiments} \dacrevise{with an \dacrevise{Intel} SGX+GPU prototype} on MoE-LLMs demonstrating fidelity preservation, attestation reliability, \dacrevise{runtime efficiency,} and \dacrevise{model-replacement detection}.
\end{itemize}

\section{Background and Related Work}

\subsection{On-Device Mixture-of-Experts Deployment}\label{subsec:moe_related_work}

MoE-LLMs~\cite{liu2024deepseek,yang2025qwen3} improve over the dense model architecture~\cite{dubey2024llama,bai2023qwen} by replacing the dense feed-forward network (FFN) with a set of $N$ experts. The experts are routed by a gating network that, for an input token, computes \dacrevise{a routing score per expert} and selects the top-\dacrevise{scoring} experts to process the token. The layer output is the \dacrevise{score-}weighted sum of \dacrevise{expert outputs}.

Deploying MoE-LLMs on edge devices requires dedicated system–model co-design to enable efficient inference under memory and performance constraints. To \dacrevise{reduce} memory usage, some methods~\cite{yi2023edgemoe,kong2023swapmoe,zhong2024adapmoe} propose offloading infrequently activated experts \dacrevise{to CPU memory or secondary storage}, and dynamically loading them only when selected by the router during inference. To improve performance, some works~\cite{zhou2025floe,hwang2024pre} simplify \dacrevise{expert selection in the router} or replace standard expert modules with more hardware-friendly structures.  In addition, mixed-precision inference~\cite{duanmu2025mxmoe,huang2026dymoe,huang2024mixture,chen2025eac,chitty2025mopeq} is adopted to assign different numerical precisions to different model components (e.g., experts and routers) according to their sensitivity and contribution to model quality. 

\subsection{Attestation in Trusted Execution Environments}\label{subsec:attestation_related_work}

\dacrevise{A TEE} provides a hardware-isolated enclave that preserves the confidentiality and integrity of sensitive code and data~\cite{costan2016intel}. Prior works on full-model TEE execution run the entire inference inside the TEE\dacrevise{~\cite{zhang2024noprivacy,wang2026tzllm}}, but suffer from substantial overhead due to limited TEE compute and memory resources. While accelerator-side TEEs (e.g., NVIDIA confidential computing~\cite{nvidia2023cc}) have recently emerged, they \dacrevise{protect user data from the host rather than restricting which model the device owner can run}. For device vendors seeking to protect hardware-level IP on edge devices, attestation-based approaches are \dacrevise{better suited}: model authenticity is verified by checking embedded device-specific watermarks inside the TEE, while inference runs in the REE with minimal overhead. DeepAttest~\cite{chen2019deepattest} first demonstrated this design for DNNs. \dacrevise{Subsequent work}~\cite{zhang2025attestllm} extended TEE-based attestation to billion-scale on-device LLMs \dacrevise{on} \dacrevise{CPU-only Arm TrustZone} \dacrevise{devices for} integrity and provenance verification.

\section{Problem Formulation}

\subsection{Threat Model}\label{subsec:threat_model}

\paragraph{\textbf{Scenario}} When deploying MoE-LLMs on edge devices, \dacrevise{end users} and resellers along the supply chain often have full access to the on-device models. \dacrevise{Adversaries may exploit} the optimized hardware to host unauthorized or modified models, infringing hardware-level IP.

\paragraph{\textbf{Adversary's capability}} We assume the adversary \dacrevise{controls the REE OS and} \dacrevise{can replace on-device models in} the REE, but the TEE remains tamper-resistant. \dacrevise{A hypervisor, verified by the hardware root of trust during secure boot and running below the REE OS,} can monitor the memory pages associated with the model weights to detect runtime tampering, which is consistent with prior attestation work~\cite{chen2019deepattest,zhang2025attestllm}. \dacrevise{It binds REE execution to verified weights, while the TEE holds the attestation secrets.} The adversary is aware of the general watermarking algorithm, but does not have access to the critical attestation details. The watermark insertion algorithm hyperparameters (e.g., random seed, watermark coefficients) are beyond the attacker's reach. The online attestation's \dacrevise{trigger activations} and watermark keys are stored \dacrevise{encrypted} in shuffled memory. \dacrevise{The attestation timeout is enforced by the hypervisor, and} random sampling \dacrevise{is} performed inside the TEE\dacrevise{; both} are therefore outside the adversary’s control. \dacrevise{Side-channel attacks on the enclave (e.g., cache timing, page-table manipulation) are orthogonal and addressed by existing defenses~\cite{liu2025shieldmmu}.}

\paragraph{\textbf{Adversary's goal and potential attacks}} \dacrevise{To run unauthorized models on the vendor's hardware, the adversary may mount two types of attacks}: (1) \textbf{model replacement attacks}, which substitute the legitimate model, or a subset of MoE-LLM layers, with a fine-tuned variant of the same architecture to bypass attestation; (2) \textbf{TEE system-level attacks}, where the adversary bypasses the attestation by \dacrevise{blocking or delaying the TEE's attestation verdicts}, or by dispatching the watermarked model only during attestation while executing a different adversarial model in the REE.

\subsection{Challenges}\label{subsec:challenges}

First, \dacrevise{unlike dense LLMs}~\cite{zhang2025attestllm}, MoE-LLMs are sensitive to token routing. Watermark insertion may disrupt the token dispatching in MoE-LLM layers and lead to significant performance degradation. 
\dacrevise{Second}, GPU-accelerated MoE inference introduces a new host–device communication path that was not present in the Arm TrustZone-based attestation~\cite{zhang2025attestllm}. In addition, due to the sparse nature of MoE-LLMs, tokens are routed dynamically to different experts, all of which need to be securely attested during inference. As a result, building an efficient MoE attestation pipeline requires the co-optimization of watermark verification computation, REE–TEE communication, and secure expert selection for attestation. 

\section{\sys{} Method}

\begin{figure*}[!ht]
    \centering
    \includegraphics[width=\textwidth]{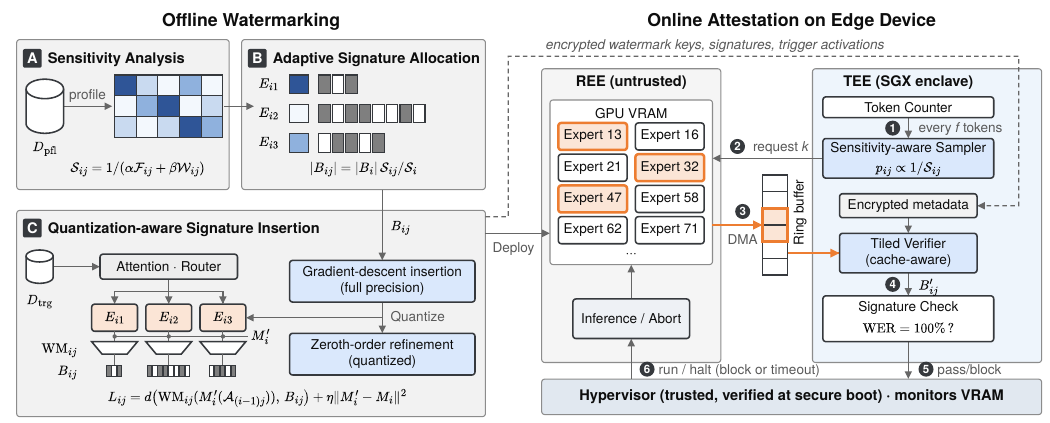}
    \caption{\dacrevise{\sys{} overview.} \textbf{Offline Watermarking}\dacrevise{: (A) sensitivity analysis, (B) signature allocation, (C) quantization-aware insertion; each $\mathrm{WM}_{ij}$ projects the output of $M^\prime_i$ on expert $j$'s trigger input.} \textbf{Online Attestation}\dacrevise{: \step{1} trigger, \step{2} sensitivity-aware sampling, \step{3} DMA transfer, \step{4} tiled verification, \step{5} signature check, \step{6} hypervisor-enforced run/halt.}}
    \label{fig:diagram}
\end{figure*}

\dacrevise{Fig.}~\ref{fig:diagram} shows the high-level flow of the various steps performed in \sys{} to protect hardware-level IP.

\subsection{Offline Watermarking}\label{subsec:offline_wm}

\noindent\underline{\textbf{Sensitivity analysis}} We leverage a profiling dataset $D_{\dacrevise{\text{pfl}}}$ \dacrevise{that activates every expert}, consisting of natural language~\cite{2020t5}, coding~\cite{Lai2022DS1000}, and mathematical reasoning tasks~\cite{cobbe2021gsm8k}, to keep track of each expert's activation frequency $\mathcal{F}$ and \dacrevise{routing} weights $\mathcal{W}$. For the $j$-th expert in the $i$-th MoE-LLM layer, the activation frequency $\mathcal{F}_{ij}$ is \dacrevise{the share of expert assignments in $D_{\text{pfl}}$ that go to the expert}.  The \dacrevise{routing} \dacrevise{weight $\mathcal{W}_{ij}$ is the expert's mean routing score over the tokens routed to it}. The \dacrevise{tolerance} score $\mathcal{S}$ is \dacrevise{the reciprocal of the sum of $\mathcal{F}$ and $\mathcal{W}$ weighted by} hyperparameters $\alpha$ and $\beta$\dacrevise{,} as in Eq.~\eqref{eq:sensitivity}. A smaller \dacrevise{tolerance} score $\mathcal{S}$ indicates that the expert is activated more often and contributes more to the final outcome\dacrevise{, i.e., it is more sensitive}. 

\begin{equation}
    \label{eq:sensitivity}
    \mathcal{S}_{\dacrevise{ij}} = \frac{1}{\alpha \mathcal{F}_{\dacrevise{ij}} + \beta \mathcal{W}_{\dacrevise{ij}}}
\end{equation}

\noindent\underline{\textbf{Adaptive signature insertion}} 
We set up a trigger dataset $D_{\dacrevise{\text{trg}}}$ \dacrevise{that activates every expert}. As in \dacrevise{Fig.~\ref{fig:diagram}(C)}, when the trigger dataset $D_{\dacrevise{\text{trg}}}$ is taken as input, \dacrevise{the input to $M_i$ that routes to its $j$-th expert $E_{ij}$ is $\mathcal{A}_{(i-1)j}$. For each activated $E_{ij}$,} 
\sys{} encodes signatures by mapping the \dacrevise{layer output} to the watermarking space by a watermark matrix $\dacrevise{\mathrm{WM}_{ij}}$. The \dacrevise{projected layer output} \dacrevise{should} approximate the signature $B_{ij}$ in the watermarking space.

To achieve this, we first adaptively \dacrevise{split} the \dacrevise{binary} signature $B_i$ \dacrevise{across experts (Fig.~\ref{fig:diagram}(B))}. For $E_{ij}$, its \dacrevise{tolerance} score is $\dacrevise{\mathcal{S}_{ij}}$, and the layer-wise \dacrevise{tolerance} is calculated as $\dacrevise{\mathcal{S}_i = \sum_{j=1}^{N} \mathcal{S}_{ij}}$. To maintain fidelity, \sys{} allocates more \dacrevise{signature bits} to less sensitive experts and \dacrevise{fewer} to more sensitive ones following Eq.~\eqref{eq:sig_length}\dacrevise{, rounded to sum to $|B_i|$}.

\begin{equation}
    \label{eq:sig_length}
    \dacrevise{|B_{ij}|} = |B_i| \times \dacrevise{\frac{\mathcal{S}_{ij}}{\mathcal{S}_i}}
\end{equation}

We \dacrevise{define the loss} in Eq.~\eqref{eq:optim}, \dacrevise{with} two parts: (1) \textit{WM Insertion} \dacrevise{(WM: watermark)}: \dacrevise{the layer output, projected by $\mathrm{WM}_{ij}$,} is close to $B_{ij}$ in the watermarking space \dacrevise{under a reconstruction loss $d$}, and (2) \textit{Quality Preservation}: the watermarked layer $M_i^\prime$ remains close to $M_i$\dacrevise{, weighted by $\eta$}. 

\begin{equation}
\label{eq:optim}
\begin{aligned}
L_{ij} = {} &
\underbrace{\dacrevise{d}\Bigl(\dacrevise{\mathrm{WM}}_{ij}\bigl(M^\prime_i(\mathcal{A}_{(i-1)j})\bigr),\, \dacrevise{B_{ij}}\Bigr)}_{\textit{WM Insertion}} \\
&{}+ \eta\underbrace{\lVert M_i^\prime - M_i \rVert^2}_{\textit{Quality Preservation}}
\end{aligned}
\end{equation}

\sys{} leverages a quantization-aware \dacrevise{signature} insertion algorithm to minimize $L_{ij}$, as shown in Algorithm~\ref{alg:two_stage_watermarking}. In the pre-quantization \dacrevise{stage}, \sys{} minimizes the loss using gradient descent on the full-precision model. After quantization, it further refines the watermark with zeroth-order optimization, which \dacrevise{suits} discrete quantized parameters. Due to the sensitivity of token routing, \sys{} \dacrevise{minimizes} the \dacrevise{summed} loss \dacrevise{of all experts in the layer} \dacrevise{over $M_i^\prime$ and the watermark matrices $\mathrm{WM}_{ij}$}.

\begin{algorithm}[!ht]
\caption{Quantization-aware Signature Insertion}
\label{alg:two_stage_watermarking}
\small
\begin{algorithmic}
  \Require MoE layer $M_i$ with experts $\{E_{ij}\}_{j=1}^{\dacrevise{N}}$, activation\dacrevise{s} $\dacrevise{\{\mathcal{A}_{(i-1)j}\}}$, signature $B_i$
  \Ensure Watermarked and quantized MoE layer $M_i^\prime$\dacrevise{ and $\{\mathrm{WM}_{ij}\}$}
  
  \State Initialize $M_i^\prime \gets M_i$
  \State Compute \dacrevise{tolerance scores} $\dacrevise{\{\mathcal{S}_{ij}\}_{j=1}^{N}}$ to allocate \dacrevise{signatures} $\{B_{ij}\}_{j=1}^{\dacrevise{N}}$

  \For{\dacrevise{each pre-quantization epoch}}
      \For{each activated expert $E_{ij}$ under $D_{\dacrevise{\text{trg}}}$}
          \State Compute \dacrevise{$L_{ij}$ using Eq.~\eqref{eq:optim}}
      \EndFor
      \State Aggregate layer loss \dacrevise{over all experts}
      \State Update $\{E_{ij}\}$ in $M_i^\prime$ and $\{\dacrevise{\mathrm{WM}}_{ij}\}$ using gradient descent
  \EndFor

  \State Quantize $M_i^\prime$

  \For{\dacrevise{each post-quantization epoch}}
      \For{each activated expert $E_{ij}$ under $D_{\dacrevise{\text{trg}}}$}
          \State \dacrevise{Update $E_{ij}$ in $M_i^\prime$ by zeroth-order optimization}
      \EndFor
  \EndFor
\end{algorithmic}
\end{algorithm}

\noindent\underline{\textbf{Efficient signature verification}}  As the signatures are encoded onto the output of each MoE-LLM layer when activated by $D_{\dacrevise{\text{trg}}}$, \dacrevise{we verify each expert $E_{ij}$ individually through its layer output on the trigger activations routed to it.} The \dacrevise{decoded} signature $B_{ij}^\prime$ \dacrevise{(the $\mathrm{WM}_{ij}$ output in Eq.~\eqref{eq:optim})} is verified as in Eq.~\eqref{eq:verification}, where $B_{ij}$ is the encoded signature\dacrevise{, $b_{ijq}$ and $b^\prime_{ijq}$ are the $q$-th bits of $B_{ij}$ and $B_{ij}^\prime$}\dacrevise{.} $\dacrevise{\mathrm{WER}_i}$ is the watermark extraction rate for the $i$-th layer\dacrevise{, weighted by signature length}.

\begin{equation}
    \label{eq:verification}
    \dacrevise{\mathrm{WER}_i} = \dacrevise{\frac{\sum_{j=1}^{\dacrevise{N}}\sum_{q=1}^{|B_{ij}|}\mathbf{1}[b^\prime_{ijq}=b_{ijq}]}{\sum_{j=1}^{\dacrevise{N}}|B_{ij}|}\times 100\%}
\end{equation}

To ensure efficiency, for $D_{\dacrevise{\text{trg}}}$ consisting of multiple prompts, we save the activation $\mathcal{A}$ for each layer's input and keep track of the expert being activated. \dacrevise{To verify} the watermark of expert $E_{ij}$, \sys{} uses the activation $\mathcal{A}_{(i-1)j}$ that activates the $j$-th expert as input and \dacrevise{reconstructs the layer output} \dacrevise{with the layer's runtime weights}. \dacrevise{This avoids whole-model inference during expert verification.}

\subsection{Online Attestation}\label{subsec:online_attest}

The TEE triggers attestation every $f$ generated tokens~\dacrevise{(\step{1})}. At each round, \sys{} \dacrevise{samples experts} \dacrevise{(\step{2})} according to the sensitivity-aware policy described below and verifies them in three stages:
(i)~\emph{secure transfer} \dacrevise{(\step{3})}: \dacrevise{the runtime weights needed to verify the selected experts are sent} from the REE to the TEE;
(ii)~\emph{signature decoding} \dacrevise{(\step{4})}: the TEE \dacrevise{reconstructs the corresponding layer outputs} and decodes \dacrevise{the selected experts'} \dacrevise{signatures};
(iii)~\emph{verification} \dacrevise{(\step{5}--\step{6})}: the decoded signatures are compared against \dacrevise{the device-specific signatures}. If the signatures match, inference continues; otherwise, \dacrevise{the hypervisor halts REE execution}.

\sys{} instantiates the TEE using Intel SGX~\cite{costan2016intel} with Gramine~\cite{tsai2017graphene} \dacrevise{as the enclave runtime.} \dacrevise{For runtime protection}, (a) \dacrevise{the hypervisor halts} REE inference if \dacrevise{no authenticated pass verdict arrives from the enclave} within the expected window; (b) expert selection is generated inside the enclave to prevent the adversary's manipulation; (c) attestation metadata (\dacrevise{e.g.}, watermark keys\dacrevise{, signatures,} and trigger activations $\mathcal{A}$) are encrypted in \dacrevise{shuffled} memory regions.  

\dacrevise{To bind execution to verified weights, the hypervisor registers and pins the VRAM mappings of the weight buffers used by inference kernels. Attestation DMA reads these same live buffers, with IOMMU checks restricting transfers to approved ranges; the hypervisor halts REE execution upon unauthorized writes, remapping, or kernel redirection. To reduce attestation overhead while maintaining coverage, \sys{} further applies the following optimizations.}

\noindent\underline{\textbf{Communication--computation overlap}} During attestation, \sys{} leverages a shared-memory ring-buffer design, which is accessible to both the REE and the TEE for transferring \dacrevise{the sampled weights}. On the REE side, attestation data are moved from GPU memory into the shared-memory region via DMA. On the TEE side, the verifier reads the data directly from the shared region without requiring extra copies.  A lightweight status protocol coordinates the producer and consumer. 
While the TEE verifies the current expert, the REE simultaneously transfers subsequent experts into the shared-memory buffer. 

\begin{figure}[!ht]
    \centering
    \includegraphics[width=\columnwidth]{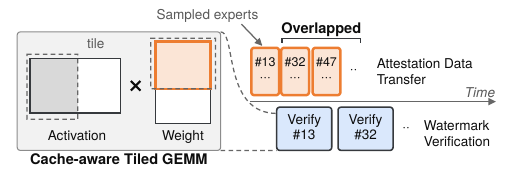}
    \caption{Overlapped \dacrevise{attestation (steps \step{3} and \step{4} in Fig.~\ref{fig:diagram}): the next sampled expert is transferred while the current one is verified with a} cache-aware \dacrevise{tiled GEMM.}}
    \label{fig:pipeline}
\end{figure}

\noindent\underline{\textbf{Cache-aware expert verification}}
Processing an entire expert's weight matrix inside the TEE at once can exceed the last-level cache capacity, causing thrashing and degrading verification throughput. 
To address this, \sys{} adopts a \emph{tiled computation} design. 
As illustrated in \dacrevise{Fig.}~\ref{fig:pipeline}, each expert matrix is partitioned along the \dacrevise{reduction dimension into tiles that remain} cache-resident inside the TEE during computation. 
Each tile is processed using SIMD instructions and immediately consumed by the GEMM kernel before the next tile is loaded. 

 \noindent\underline{\textbf{Sensitivity-aware attestation}}
Rather than sampling uniformly, the verifier assigns each expert a sampling probability \dacrevise{$p_{ij}$} inversely proportional to its \dacrevise{tolerance} score $\mathcal{S}_{\dacrevise{ij}}$ (Eq.~\eqref{eq:sensitivity}), so that experts with smaller $\mathcal{S}_{\dacrevise{ij}}$ (i.e., more frequently activated and more important) are verified more often.
\dacrevise{Each round makes $k$ independent draws with replacement from the expert pool, using fixed probabilities $p_{\dacrevise{ij}}\dacrevise{{>}0}$ across rounds.} If an adversary tampers with a set $\mathcal{T}$ of experts, the probability that \dacrevise{no expert in $\mathcal{T}$ is sampled within $r$ rounds} is:
\begin{equation}\label{eq:evasion_moe}
P_{\dacrevise{\text{miss}}} = \Big(1 - \sum\nolimits_{(i,j) \in \mathcal{T}} p_{\dacrevise{ij}}\Big)^{r \cdot k}
\end{equation}
Under uniform sampling, $p_{\dacrevise{ij}}$ \dacrevise{is identical for all experts across all MoE layers}, so $P_{\dacrevise{\text{miss}}}$ is the same regardless of which experts are tampered. Under sensitivity-aware sampling, tampering with high-impact experts yields a significantly lower $P_{\dacrevise{\text{miss}}}$.

\section{Experiments}
\begin{table*}[!t]
\centering
\paperTableStyle
\caption{Model quality, watermark reliability, and inference efficiency of AttestMoE. WER and APR are 100\% for all configurations. \dacrevise{Max PPL increase (INT4 / INT8): 0.15 / 0.04; mean relative accuracy degradation:} 0.06\% / 0.17\%. Throughput is per request at batch size 32; overhead is relative to GPU-only.}
\label{tab:performance}
\begin{tikzpicture}[remember picture]
\node[inner sep=0pt] (tab) {
\begin{tabular}{@{}>{\raggedright\arraybackslash}p{72pt} >{\centering\arraybackslash}p{36pt}@{\hspace{4pt}}>{\columncolor{ourcol}\centering\arraybackslash}p{36pt} >{\centering\arraybackslash}p{40pt}@{\hspace{4pt}}>{\columncolor{ourcol}\centering\arraybackslash}p{40pt} @{\hspace{8pt}\tikz[remember picture,overlay]{\coordinate (divider);}\hspace{8pt}} >{\centering\arraybackslash}p{40pt} >{\centering\arraybackslash}p{60pt} >{\centering\arraybackslash}p{60pt} >{\columncolor{ourcol}\centering\arraybackslash}p{60pt}}
\toprule
\multirow{2}{*}{Model} & \multicolumn{2}{c}{PPL $\downarrow$} & \multicolumn{2}{c}{Zero-shot Acc (\%) $\uparrow$} & GPU-only & TEE-only & Outsource & \cellcolor{ourcol}AttestMoE\\
\cmidrule(lr){2-3}\cmidrule(lr){4-5}\cmidrule(lr){6-6}\cmidrule(l){7-9}
& \dacrevise{w/o WM} & \dacrevise{w/ WM} & \dacrevise{w/o WM} & \dacrevise{w/ WM} & tok/s $\uparrow$ & \multicolumn{3}{c}{tok/s $\uparrow$ (overhead \% $\downarrow$)}\\
\midrule
\rowcolor{groupcol}\multicolumn{9}{l}{\textbf{INT4}}\\
Qwen3.5-35B-A3B & 8.49 & 8.31 & 74.44 & 74.38 & 58.9 & 3.2 (94.6) & 17.3 (70.6) & 50.8 (\textbf{13.8})\\
Qwen3-30B-A3B & 11.91 & 12.06 & 70.99 & 70.83 & 77.0 & 3.7 (95.2) & 15.5 (79.9) & 66.6 (\textbf{13.5})\\
Mixtral-8$\times$7B & 6.14 & 5.68 & 71.93 & 72.01 & 38.1 & 1.7 (95.5) & 8.7 (77.2) & 34.5 (\textbf{9.4})\\
\rowcolor{groupcol}\multicolumn{9}{l}{\textbf{INT8}}\\
Qwen3.5-35B-A3B & 8.17 & 8.21 & 75.48 & 75.32 & 42.5 & 2.9 (93.2) & 10.4 (75.5) & 36.2 (\textbf{14.8})\\
Qwen3-30B-A3B & 11.58 & 11.52 & 71.76 & 71.83 & 53.2 & 3.5 (93.4) & 16.8 (68.4) & 45.5 (\textbf{14.5})\\
Mixtral-8$\times$7B & 5.61 & 5.47 & 73.02 & 72.73 & 23.7 & 1.3 (94.5) & 5.6 (76.4) & 21.7 (\textbf{8.4})\\
\bottomrule
\end{tabular}};
\draw[gray!40,line width=.35pt,transform canvas={xshift=4pt}] ([yshift=-4pt]divider |- tab.north) -- ([yshift=4pt]divider |- tab.south);
\end{tikzpicture}
\end{table*}

\subsection{Experiment Setup}\label{subsec:exp_setup}
\subsubsection{Target \dacrevise{models}} We evaluate \sys{} on \dacrevise{Qwen3.5-35B-A3B~\cite{qwen35blog}, Qwen3-30B-A3B~\cite{yang2025qwen3}}, and Mixtral-8$\times$7B~\cite{jiang2024mixtral}. The models are quantized to 4-bit and 8-bit using GPTQ~\cite{frantar2022gptq}.

\subsubsection{Evaluation metrics} We evaluate \sys's performance from the following aspects: (1) Model quality: the fluency of generated \dacrevise{text} using \textit{perplexity} (PPL) on \dacrevise{the WikiText-2 test split}~\cite{merity2016pointer} and \dacrevise{mean} \textit{zero-shot accuracy} \dacrevise{across} MMLU, HellaSwag, PIQA, and WinoGrande \dacrevise{datasets}~\cite{eval-harness}; (2) Watermark extraction: the percentage of \dacrevise{correctly decoded \dacrevise{signature} bits, aggregated over all embedded bits,} by \textit{watermark extraction rate} (WER) and the percentage of \dacrevise{sampled} experts \dacrevise{passing} attestation \dacrevise{with all signature bits matching} by \textit{attestation pass rate} (APR); (3) Attestation \dacrevise{overhead}: \dacrevise{the percentage reduction in token generation throughput relative to GPU-only inference.} 

\subsubsection{System setup} \dacrevise{Offline} watermarking (Section~\ref{subsec:offline_wm}) \dacrevise{uses} a CPU/GPU server with 4 NVIDIA RTX 6000 \dacrevise{Ada} GPUs.
\dacrevise{Online} attestation (Section~\ref{subsec:online_attest}) \dacrevise{uses an} NVIDIA RTX PRO 6000 GPU and an Intel Xeon 6767P CPU\dacrevise{, representative of a GPU-equipped edge workstation for on-premises AI agents}. \dacrevise{The SGX/Gramine TEE communicates with the REE through} shared memory~\cite{kuvaiskii2022computation}. \dacrevise{Overhead includes runtime monitoring costs.} \dacrevise{The TEE logic could also run in VM-based TEEs (e.g., Intel TDX, AMD SEV-SNP)~\cite{cheng2024tdx}.}

\subsubsection{Hyperparameters} \dacrevise{For profiling}, $D_{\dacrevise{\text{pfl}}}$ \dacrevise{contains} 7k samples from C4~\cite{2020t5}, 7k samples from \dacrevise{GSM8K}~\cite{cobbe2021gsm8k}, and 1k samples from DS-1000~\cite{Lai2022DS1000}. $D_{\dacrevise{\text{trg}}}$ \dacrevise{covers all experts using samples from} WikiText-2 \dacrevise{(train split)}~\cite{merity2016pointer}, \dacrevise{GSM8K}~\cite{cobbe2021gsm8k}, and DS-1000~\cite{Lai2022DS1000}. \dacrevise{Each layer uses} $|B_i| = \dacrevise{10N}$. \dacrevise{Pre-quantization runs} 30 \dacrevise{epochs} for Mixtral-8$\times$7B~\cite{jiang2024mixtral}, 
and 60 for \dacrevise{Qwen3.5-35B-A3B and Qwen3-30B-A3B}.
\dacrevise{Post-quantization runs} 30 \dacrevise{epochs} for all models. \dacrevise{Optimization stops early at} WER\dacrevise{${=}100\%$}. \dacrevise{Pre-quantization uses} Adam \dacrevise{with learning rate} $6\times10^{-5}$ \dacrevise{and} $\eta\dacrevise{=}10^{-3}$. 

\subsection{Watermarking Performance}\label{subsec:wm_perf}

The offline watermarking results are reported in Table~\ref{tab:performance}. For INT4-quantized models, \sys{} \dacrevise{increases perplexity by at most 0.15} and only \dacrevise{degrades} zero-shot accuracy by 0.06\% compared to the non-watermarked MoE-LLMs. For INT8-quantized models, the quality impact remains small, with perplexity \dacrevise{increasing by at most 0.04} and only 0.17\% degradation in zero-shot accuracy. \dacrevise{These} quality-preserving watermarked MoE-LLMs achieve 100\% watermark extraction rates and 100\% attestation pass rates. 

\subsection{Attestation Efficiency}\label{subsec:attest_overhead}

We report per-request token generation speed (tok/s) \dacrevise{at} batch size 32. \dacrevise{The overhead is calculated relative to GPU-only inference (upper bound, no attestation).} We compare against two baselines: TEE-only, which executes the full model inside the TEE, and Outsource, which offloads linear computation to the GPU while the TEE handles security-critical logic~\cite{tramer2018slalom, xue2025securing}. For \sys{}, attestation is triggered every $f{=}100$ tokens per request, and each round \dacrevise{makes $k$ expert draws ($k$ = 1/8 of all experts)}.

TEE-only inference drops to \dacrevise{1.3}--3.7 tok/s, suffering over 93\% overhead across all models, which confirms that full-TEE execution is impractical for MoE serving. The Outsource baseline improves over TEE-only, but still incurs 68--80\% overhead due to CPU-side masking and unmasking on every operation.

With \sys{}, the attestation overhead ranges from 9.4\% to 13.8\% at INT4 and 8.4\% to 14.8\% at INT8\dacrevise{, i.e., 2.7--20.3$\times$ the throughput of these TEE-based baselines}.

\subsection{Robustness}\label{subsec:robustnes}

\dacrevise{We} evaluate \sys's robustness under model replacement attacks and TEE system-level attacks. \dacrevise{We} use Mixtral-8$\times$7B quantized to INT8 as the target model. 

\subsubsection{Model replacement attacks} \dacrevise{We consider} two attack settings: full model replacement attack (Full \dacrevise{MRA}) and partial model replacement attack (Partial \dacrevise{MRA}). In Full \dacrevise{MRA}, all model parameters are fine-tuned using zeroth-order optimization on the ToxicChat dataset~\cite{lin2023toxicchat} to modify the model’s behavior while bypassing attestation. In Partial \dacrevise{MRA}, only the last four layers are tampered with using the same optimization. 

As shown in Table~\ref{tab:replacement_attack},  \sys{} can effectively detect the resulting parameter modifications through watermark verification. \dacrevise{APR is measured over sensitivity-aware draws, and every draw from the four tampered layers fails. As any mismatch halts inference, Partial MRA is detected with high probability in the first round, and Full MRA always in the first round.} 

\begin{table}[!htbp]
\centering
\paperTableStyle
\caption{Model replacement attack (\dacrevise{MRA}) performance.}
\label{tab:replacement_attack}
\begin{tabular}{>{\raggedright\arraybackslash}p{111pt}>{\centering\arraybackslash}p{58pt}>{\centering\arraybackslash}p{58pt}}
\toprule
Attack & WER (\%) & APR (\%) \\
\midrule
\rowcolor{ourcol}\dacrevise{Benign} & 100 & 100 \\
Partial \dacrevise{MRA} & 89.62 & 88.67 \\
Full \dacrevise{MRA} & 78.20 & 0 \\
\bottomrule
\end{tabular}
\end{table}

\subsubsection{\dacrevise{TEE system-level attacks}} (1) the adversary may \dacrevise{block or delay attestation verdicts; the hypervisor then halts} REE execution if \dacrevise{no authenticated verdict arrives from the TEE in time}; (2) the adversary may execute a tampered model in the REE while sending the original authorized model to the TEE for attestation. \sys{} mitigates this attack through hypervisor monitoring, which ensures the model running in the REE matches the one verified in the TEE; (3) the adversary may attempt to recover the \dacrevise{trigger activations} or watermark keys. In \sys{}, these sensitive assets are stored \dacrevise{encrypted} in shuffled memory regions.

\subsection{Ablation Study and Analysis}\label{subsec:ablation}

\subsubsection{Offline watermarking analysis}
\dacrevise{These ablations use Mixtral-8$\times$7B quantized to INT8.}

\paragraph{\textbf{Watermark before/after quantization}}  We analyze the watermarking performance before and after quantization in Table~\ref{tab:before_after_quantization}. As seen, performing additional watermarking optimization after quantization \dacrevise{refines the watermark and raises} WER and APR to 100\%. However, performing watermark insertion only after quantization requires substantially more optimization steps to achieve high WER since multiple experts' signature insertion objectives must be optimized jointly. Thus, post-quantization-only insertion yields lower WER and APR.

\begin{table}[!htbp]
\centering
\paperTableStyle
\setlength{\tabcolsep}{3pt}
\caption{\dacrevise{Watermark insertion stages. Acc: zero-shot accuracy.}}
\label{tab:before_after_quantization}
\begin{tabular}{>{\raggedright\arraybackslash}p{65pt}>{\centering\arraybackslash}p{27pt}>{\centering\arraybackslash}p{42pt}>{\centering\arraybackslash}p{43pt}>{\centering\arraybackslash}p{43pt}}
\toprule
\dacrevise{WM insertion} & PPL $\downarrow$ & Acc (\%) $\uparrow$ & \makebox[43pt][c]{WER (\%) $\uparrow$} & \makebox[43pt][c]{APR (\%) $\uparrow$} \\
\midrule
\dacrevise{Pre-quant. only} & 5.47 & 72.85 & 99.84 & 93.75 \\
\dacrevise{Post-quant. only} & 5.64 & 70.82 & 88.40 & 48.82 \\
\rowcolor{ourcol}\sys{} & 5.47 & 72.73 & \textbf{100} & \textbf{100} \\
\bottomrule
\end{tabular}
\end{table}

\paragraph{\dacrevise{\textbf{Signature allocation policies}}}
\dacrevise{We compare adaptive, random, and uniform signature allocation under the same total \dacrevise{signature} budget. Random allocation distributes bits randomly across experts, while uniform allocation assigns equal signature lengths. As shown in Table~\ref{tab:allocation}, adaptive allocation achieves lower PPL and higher zero-shot accuracy than both baselines.}

\begin{table}[!htbp]
\centering
\paperTableStyle
\setlength{\tabcolsep}{3pt}
\caption{\dacrevise{Equal-budget signature allocation. Acc: zero-shot accuracy.}}
\label{tab:allocation}
\begin{tabular}{>{\raggedright\arraybackslash}p{52pt}*{2}{>{\centering\arraybackslash}p{56pt}}>{\columncolor{ourcol}\centering\arraybackslash}p{56pt}}
\toprule
\dacrevise{Metric} & \dacrevise{Random} & \dacrevise{Uniform} & \dacrevise{Adaptive} \\
\midrule
\dacrevise{PPL $\downarrow$} & \dacrevise{5.68} & \dacrevise{5.75} & \dacrevise{\textbf{5.47}} \\
\dacrevise{Acc (\%) $\uparrow$} & \dacrevise{71.10} & \dacrevise{72.29} & \dacrevise{\textbf{72.73}} \\
\bottomrule
\end{tabular}
\end{table}

\begin{figure}[!htbp]
    \centering
    \subfloat[Frequency heatmap]{\label{f:freq} \includegraphics[width=0.485\columnwidth]{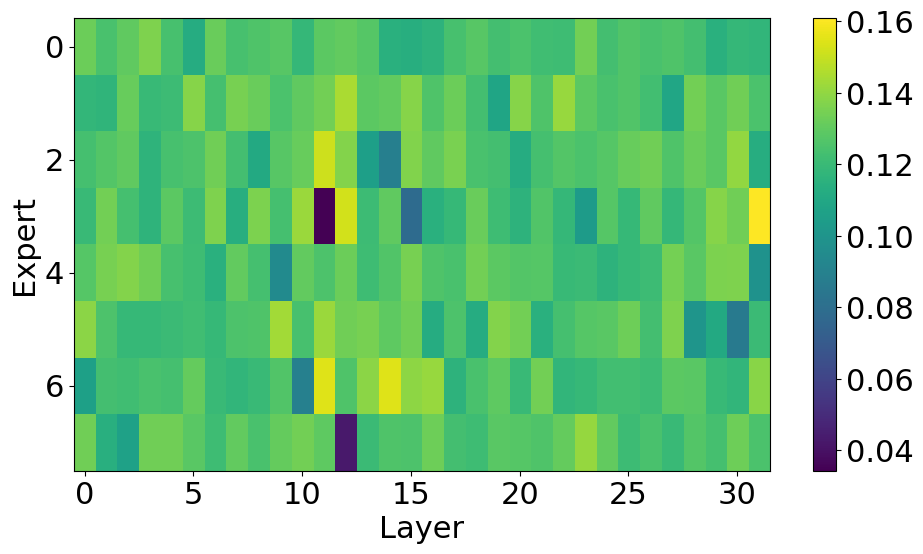}}
    \subfloat[Weight heatmap]{\label{f:act} \includegraphics[width=0.485\columnwidth]{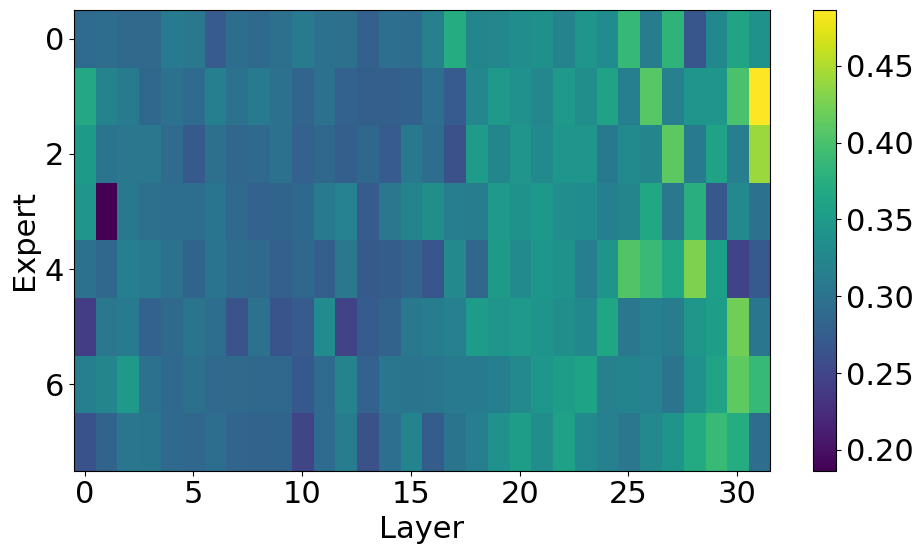}}
    \caption{\dacrevise{(a) Activation frequency and (b) routing weight of each expert across layers (Mixtral-8$\times$7B).}}
    \label{fig:expert_visual}
\end{figure}

\paragraph{\textbf{\dacrevise{Expert} frequency and weights}}
We show the experts' \dacrevise{varying} activation frequency and \dacrevise{routing} weights across layers in \dacrevise{Fig.}~\ref{fig:expert_visual}, measured as in the sensitivity analysis (Section~\ref{subsec:offline_wm}). Some experts are selected far more often than others, and their routing weights also vary substantially. Thus, \sys{} allocates signatures adaptively \dacrevise{to preserve quality}.

\subsubsection{Online attestation overhead analysis} 

\begin{figure}[!ht]
    \centering
    \includegraphics[width=\columnwidth]{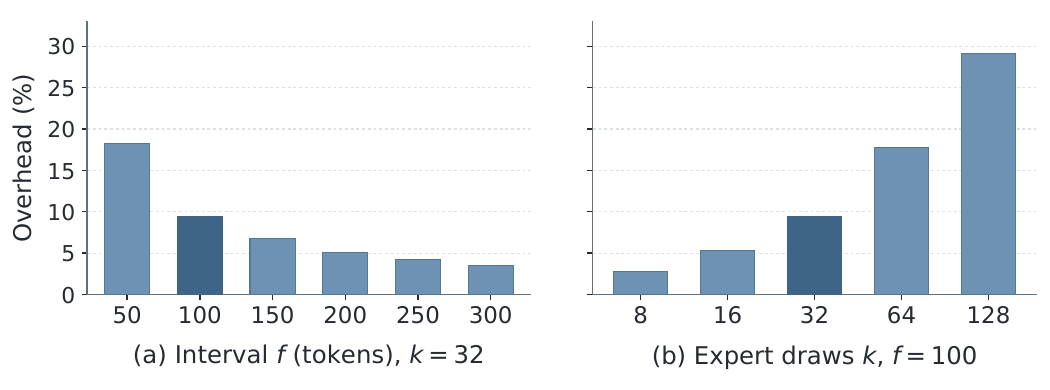}
    \caption{{Attestation overhead (\%) \dacrevise{versus} ($f$, $k$) on Mixtral-8$\times$7B (INT4). \dacrevise{(a)} varying $f$ with $k{=}32$\dacrevise{;} \dacrevise{(b)} varying $k$ with $f{=}100$. \dacrevise{Dark bars: default setting.}}}
    \label{fig:sensitivity}
\end{figure}

\paragraph{\textbf{Attestation overhead with ($f$, $k$) choices}} The attestation interval $f$ and \dacrevise{expert draws} per round $k$ balance overhead and attestation strength. As shown in \dacrevise{Fig.}~\ref{fig:sensitivity} on Mixtral-8$\times$7B (INT4, 256 total experts), overhead decreases from 18.2\% to 3.5\% as $f$ increases from 50 to 300 \dacrevise{(a)}, and grows from 2.8\% to 29.1\% as $k$ increases from 8 to 128 \dacrevise{(b)}, scaling sub-linearly with $k$. We use $f{=}100$ and $k$ equal to 1/8 of the total experts as defaults, which keeps the overhead below 15\% for all models (Table~\ref{tab:performance}).

\paragraph{\textbf{Attestation with system optimizations}} 
We evaluate each optimization independently on Mixtral-8$\times$7B. As shown in Table~\ref{tab:optimization}, without optimization the overhead is 12.6\% (INT4) / 11.7\% (INT8). Communication--computation overlap alone reduces it to 11.6\% / 10.6\%, as the REE transfers the next expert while the TEE verifies the current one, hiding part of the transfer latency. Cache-aware tiled verification alone reduces it to 10.6\% / 9.8\%, because tiling keeps the working set within the last-level cache and avoids repeated DRAM accesses. Combining both, \sys{} \dacrevise{achieves} 9.4\% / 8.4\%.

\begin{table}[!htbp]
\centering
\paperTableStyle
\setlength{\tabcolsep}{3pt}
\caption{Attestation overhead (\%) \dacrevise{on Mixtral-8$\times$7B. Both combines communication--computation overlap and cache-aware tiling (AttestMoE).}}
\label{tab:optimization}
\begin{tabular}{>{\raggedright\arraybackslash}p{42pt}*{3}{>{\centering\arraybackslash}p{43pt}}>{\columncolor{ourcol}\centering\arraybackslash}p{43pt}}
\toprule
\dacrevise{Precision} & \dacrevise{None} & \dacrevise{Overlap} & \dacrevise{Tiling} & \dacrevise{Both} \\
\midrule
INT4 & 12.6 & 11.6 & 10.6 & \textbf{9.4} \\
INT8 & 11.7 & 10.6 & 9.8 & \textbf{8.4} \\
\bottomrule
\end{tabular}
\end{table}

\paragraph{\textbf{Sensitivity-aware \dacrevise{attestation}}} An adversary would likely target the more frequently activated experts to maximize the impact of the attack. On Mixtral-8$\times$7B (256 experts, $k{=}32$, $r{=}10$), \dacrevise{when the 4 most frequently activated experts are tampered with,} uniform sampling yields $P_{\dacrevise{\text{miss}}} = 6.48 \times 10^{-3}$, \dacrevise{while} sensitivity-aware sampling reduces \dacrevise{it} to $1.84 \times 10^{-3}$ ($3.5\times$ lower). \dacrevise{Verification effort is thus concentrated on the experts whose tampering is most damaging.}

\section{Conclusion}
In this paper, we present \sys, \dacrevise{an} attestation framework for MoE-LLMs that \dacrevise{embeds adaptive per-expert watermarks and} \dacrevise{verifies model authenticity} on vendor-optimized edge devices\dacrevise{, with} system-level optimizations \dacrevise{that} reduce \dacrevise{REE–TEE} communication \dacrevise{and verification overhead}. \dacrevise{Across all evaluated MoE-LLMs, \sys{} preserves model quality and attains 100\% WER and APR with 2.7--20.3$\times$ higher inference throughput than TEE-based secure inference baselines. Its system optimizations cut the attestation cost on Mixtral-8$\times$7B by 25--28\% at INT4 and INT8, and sensitivity-aware sampling lowers $P_{\text{miss}}$ for the most frequently activated experts by $3.5\times$.}


\clearpage
\bibliographystyle{IEEEtran}
\bibliography{bib}

@inproceedings{huang2024mixture,
  title={Mixture compressor for mixture-of-experts {LLMs} gains more},
  author={Huang, Wei and Liao, Yue and Liu, Jianhui and He, Ruifei and Tan, Haoru and Zhang, Shiming and Li, Hongsheng and Liu, Si and Qi, Xiaojuan},
  booktitle={International Conference on Learning Representations (ICLR)},
  year={2025}
}

@misc{eval-harness,
  author       = {Gao, Leo and
                  others},
  title        = {A framework for few-shot language model evaluation},
  month        = sep,
  year         = 2021,
  howpublished = {Zenodo software},
  note         = {Version v0.0.1},
}

@misc{qwen35blog,
    title = {{Qwen3.5}: Towards native multimodal agents},
    author = {{Qwen Team}},
    howpublished = {\url{https://qwen.ai/blog?id=qwen3.5}},
    year = {2026}
}

@inproceedings{Lai2022DS1000,
  title={{DS-1000}: A natural and reliable benchmark for data science code generation},
  author={Lai, Yuhang and Li, Chengxi and Wang, Yiming and Zhang, Tianyi and Zhong, Ruiqi and Zettlemoyer, Luke and Yih, Wen-tau and Fried, Daniel and Wang, Sida and Yu, Tao},
  booktitle={International Conference on Machine Learning (ICML)},
  year={2023}
}

@article{jiang2024mixtral,
  title={{Mixtral} of experts},
  author={Jiang, Albert Q and Sablayrolles, Alexandre and Roux, Antoine and Mensch, Arthur and Savary, Blanche and Bamford, Chris and Chaplot, Devendra Singh and {de las Casas}, Diego and Hanna, Emma Bou and Bressand, Florian and others},
  journal={arXiv preprint arXiv:2401.04088},
  year={2024}
}

@inproceedings{merity2016pointer,
  title={Pointer sentinel mixture models},
  author={Merity, Stephen and Xiong, Caiming and Bradbury, James and Socher, Richard},
  booktitle={International Conference on Learning Representations (ICLR)},
  year={2017}
}

@article{pinto2019demystifying,
  title={Demystifying {Arm TrustZone}: A comprehensive survey},
  author={Pinto, Sandro and Santos, Nuno},
  journal={ACM Computing Surveys},
  volume={51},
  number={6},
  pages={1--36},
  year={2019},
  publisher={ACM New York, NY, USA}
}

@inproceedings{montagna2024llm,
  title={{LLM}-based solutions for healthcare chatbots: A comparative analysis},
  author={Montagna, Sara and Aguzzi, Gianluca and Ferretti, Stefano and Pengo, Martino Francesco and Klopfenstein, Lorenz Cuno and Ungolo, Michelangelo and Magnini, Matteo},
  booktitle={2024 IEEE International Conference on Pervasive Computing and Communications Workshops and other Affiliated Events (PerCom Workshops)},
  pages={346--351},
  year={2024},
  organization={IEEE}
}

@inproceedings{duanmu2025mxmoe,
  title={{MxMoE}: Mixed-precision quantization for {MoE} with accuracy and performance co-design},
  author={Duanmu, Haojie and Li, Xiuhong and Yuan, Zhihang and Zheng, Size and Duan, Jiangfei and Zhang, Xingcheng and Lin, Dahua},
  booktitle={International Conference on Machine Learning (ICML)},
  year={2025}
}

@inproceedings{zhong2024adapmoe,
  title={{AdapMoE}: Adaptive sensitivity-based expert gating and management for efficient {MoE} inference},
  author={Zhong, Shuzhang and Liang, Ling and Wang, Yuan and Wang, Runsheng and Huang, Ru and Li, Meng},
  booktitle={Proceedings of the 43rd IEEE/ACM International Conference on Computer-Aided Design (ICCAD)},
  pages={1--9},
  year={2024}
}

@article{huang2026dymoe,
  title={{DyMoE}: Dynamic expert orchestration with mixed-precision quantization for efficient {MoE} inference on edge},
  author={Huang, Yuegui and others},
  journal={arXiv preprint arXiv:2603.19172},
  year={2026}
}

@inproceedings{chen2019deepattest,
  title={{DeepAttest}: An end-to-end attestation framework for deep neural networks},
  author={Chen, Huili and Fu, Cheng and Rouhani, Bita Darvish and Zhao, Jishen and Koushanfar, Farinaz},
  booktitle={Proceedings of the 46th International Symposium on Computer Architecture (ISCA)},
  pages={487--498},
  year={2019}
}

@article{cobbe2021gsm8k,
  title={Training verifiers to solve math word problems},
  author={Cobbe, Karl and Kosaraju, Vineet and Bavarian, Mohammad and Chen, Mark and Jun, Heewoo and Kaiser, Lukasz and Plappert, Matthias and Tworek, Jerry and Hilton, Jacob and Nakano, Reiichiro and Hesse, Christopher and Schulman, John},
  journal={arXiv preprint arXiv:2110.14168},
  year={2021}
}

@article{2020t5,
  author  = {Colin Raffel and Noam Shazeer and Adam Roberts and Katherine Lee and Sharan Narang and Michael Matena and Yanqi Zhou and Wei Li and Peter J. Liu},
  title   = {Exploring the limits of transfer learning with a unified text-to-text transformer},
  journal = {Journal of Machine Learning Research},
  year    = {2020},
  volume  = {21},
  number  = {140},
  pages   = {1--67},
}

@inproceedings{chitty2025mopeq,
  title={{MoPEQ}: Mixture of mixed precision quantized experts},
  author={Chitty-Venkata, Krishna Teja and Ye, Jie and Emani, Murali},
  booktitle={Proceedings of the IEEE/CVF International Conference on Computer Vision (ICCV) Workshops},
  pages={4023--4032},
  year={2025}
}

@article{fu2025eaquant,
  title={{EAQuant}: Enhancing post-training quantization for {MoE} models via expert-aware optimization},
  author={Fu, Zhongqian and Zhao, Tianyi and Ding, Ning and Yu, Xianzhi and Li, Xiaosong and Tang, Yehui and Wang, Yunhe},
  journal={arXiv preprint arXiv:2506.13329},
  year={2025}
}

@article{liu2024deepseek,
  title={{DeepSeek-V3} technical report},
  author={Liu, Aixin and others},
  journal={arXiv preprint arXiv:2412.19437},
  year={2024}
}

@inproceedings{hwang2024pre,
  title={Pre-gated {MoE}: An algorithm-system co-design for fast and scalable mixture-of-expert inference},
  author={Hwang, Ranggi and Wei, Jianyu and Cao, Shijie and Hwang, Changho and Tang, Xiaohu and Cao, Ting and Yang, Mao},
  booktitle={Proceedings of the 51st Annual International Symposium on Computer Architecture (ISCA)},
  pages={1018--1031},
  year={2024} 
}

@inproceedings{zhou2025floe,
  title={{FloE}: On-the-fly {MoE} inference on memory-constrained {GPU}},
  author={Zhou, Yuxin and Li, Zheng and Zhang, Jun and Wang, Jue and Wang, Yiping and Xie, Zhongle and Chen, Ke and Shou, Lidan},
  booktitle={International Conference on Machine Learning (ICML)},
  year={2025}
}

@inproceedings{kong2023swapmoe,
  title={{SwapMoE}: Serving off-the-shelf {MoE}-based large language models with tunable memory budget},
  author={Kong, Rui and Li, Yuanchun and Feng, Qingtian and Wang, Weijun and Ye, Xiaozhou and Ouyang, Ye and Kong, Linghe and Liu, Yunxin},
  booktitle={Proceedings of the 62nd Annual Meeting of the Association for Computational Linguistics (ACL)},
  pages={6710--6720},
  year={2024}
}

@article{yi2023edgemoe,
  title={{EdgeMoE}: Empowering sparse large language models on mobile devices},
  author={Yi, Rongjie and Guo, Liwei and Wei, Shiyun and Zhou, Ao and Wang, Shangguang and Xu, Mengwei},
  journal={arXiv preprint arXiv:2308.14352},
  year={2023}
}

@article{yang2025qwen3,
  title={{Qwen3} technical report},
  author={Yang, An and others},
  journal={arXiv preprint arXiv:2505.09388},
  year={2025}
}

@article{bai2023qwen,
  title={{Qwen} technical report},
  author={Bai, Jinze and others},
  journal={arXiv preprint arXiv:2309.16609},
  year={2023}
}

@article{dubey2024llama,
  title={The {Llama} 3 herd of models},
  author={Dubey, Abhimanyu and others},
  journal={arXiv preprint arXiv:2407.21783},
  year={2024}
}

@inproceedings{frantar2022gptq,
  title={{GPTQ}: Accurate post-training quantization for generative pre-trained transformers},
  author={Frantar, Elias and Ashkboos, Saleh and Hoefler, Torsten and Alistarh, Dan},
  booktitle={International Conference on Learning Representations (ICLR)},
  year={2023}
}

@article{eliseev2023fast,
  title={Fast inference of mixture-of-experts language models with offloading},
  author={Eliseev, Artyom and Mazur, Denis},
  journal={arXiv preprint arXiv:2312.17238},
  year={2023}
}

@inproceedings{dai2024deepseekmoe,
  title={{DeepSeekMoE}: Towards ultimate expert specialization in mixture-of-experts language models},
  author={Dai, Damai and Deng, Chengqi and Zhao, Chenggang and Xu, R. X. and Gao, Huazuo and Chen, Deli and Li, Jiashi and Zeng, Wangding and Yu, Xingkai and Wu, Y. and others},
  booktitle={Proceedings of the 62nd Annual Meeting of the Association for Computational Linguistics (ACL)},
  pages={1280--1297},
  year={2024}
}

@article{comanici2025gemini,
  title={{Gemini} 2.5: Pushing the frontier with advanced reasoning, multimodality, long context, and next generation agentic capabilities},
  author={Comanici, Gheorghe and others},
  journal={arXiv preprint arXiv:2507.06261},
  year={2025}
}

@inproceedings{chen2025eac,
  title={{EAC-MoE}: Expert-selection aware compressor for mixture-of-experts large language models},
  author={Chen, Yuanteng and Shao, Yuantian and Wang, Peisong and Cheng, Jian},
  booktitle={Proceedings of the 63rd Annual Meeting of the Association for Computational Linguistics (ACL)},
  pages={12942--12963},
  year={2025}
}

@article{zhang2025attestllm,
  title={{AttestLLM}: Efficient attestation framework for billion-scale on-device {LLMs}},
  author={Zhang, Ruisi and Zhao, Yifei and Javidnia, Neusha and Zheng, Mengxin and Koushanfar, Farinaz},
  journal={arXiv preprint arXiv:2509.06326},
  year={2025}
}

@article{costan2016intel,
  title={{Intel SGX} explained},
  author={Costan, Victor and Devadas, Srinivas},
  journal={Cryptology ePrint Archive},
  number={2016/086},
  year={2016}
}

@article{kuvaiskii2022computation,
  title={Computation offloading to hardware accelerators in {Intel SGX} and {Gramine} library {OS}},
  author={Kuvaiskii, Dmitrii and Kumar, Gaurav and Vij, Mona},
  journal={arXiv preprint arXiv:2203.01813},
  year={2022}
}

@misc{openclaw,
  title={{OpenClaw}: Local models},
  author={{OpenClaw}},
  year={2026},
  howpublished={\url{https://docs.openclaw.ai/gateway/local-models}},
}

@article{liu2025shieldmmu,
  title={{ShieldMMU}: Detecting and defending against controlled-channel attacks in shielding memory system},
  author={Liu, Gang and Li, Ningjie and Chen, Cen},
  journal={arXiv preprint arXiv:2509.03879},
  year={2025}
}

@inproceedings{tsai2017graphene,
  title={{Graphene-SGX}: A practical library {OS} for unmodified applications on {SGX}},
  author={Tsai, Chia-Che and Porter, Donald E and Vij, Mona},
  booktitle={USENIX Annual Technical Conference (USENIX ATC)},
  pages={645--658},
  year={2017}
}

@misc{nvidia2023cc,
  title={Confidential computing on {NVIDIA} {H100} {GPUs} for secure and trustworthy {AI}},
  author={Apsey, Emily and Rogers, Phil and O'Connor, Michael and Nertney, Rob},
  year={2023},
  howpublished={\url{https://developer.nvidia.com/blog/confidential-computing-on-h100-gpus-for-secure-and-trustworthy-ai/}}
}

@inproceedings{lin2023toxicchat,
  title={{ToxicChat}: Unveiling hidden challenges of toxicity detection in real-world user-{AI} conversation},
  author={Lin, Zi and Wang, Zihan and Tong, Yongqi and Wang, Yangkun and Guo, Yuxin and Wang, Yujia and Shang, Jingbo},
  booktitle={Findings of the Association for Computational Linguistics: EMNLP 2023},
  pages={4694--4702},
  year={2023}
}

@inproceedings{tramer2018slalom,
  title={Slalom: Fast, verifiable and private execution of neural networks in trusted hardware},
  author={Tram{\`e}r, Florian and Boneh, Dan},
  booktitle={International Conference on Learning Representations (ICLR)},
  year={2019}
}

@article{xue2025securing,
  title={Securing transformer-based {AI} execution via unified {TEEs} and crypto-protected accelerators},
  author={Xue, Jiaqi and Zhao, Yifei and Zheng, Mengxin and Yao, Fan and Solihin, Yan and Lou, Qian},
  journal={arXiv preprint arXiv:2507.03278},
  year={2025}
}

@inproceedings{zhang2024noprivacy,
  title={No privacy left outside: On the (in-)security of {TEE}-shielded {DNN} partition for on-device {ML}},
  author={Zhang, Ziqi and Gong, Chen and Cai, Yifeng and Yuan, Yuanyuan and Liu, Bingyan and Li, Ding and Guo, Yao and Chen, Xiangqun},
  booktitle={IEEE Symposium on Security and Privacy (S\&P)},
  year={2024}
}

@inproceedings{wang2026tzllm,
  title={{TZ-LLM}: Protecting on-device large language models with {Arm TrustZone}},
  author={Wang, Xunjie and Shi, Jiacheng and Zhao, Zihan and Yu, Yang and Hua, Zhichao and Gu, Jinyu},
  booktitle={Proceedings of the European Conference on Computer Systems (EuroSys)},
  year={2026}
}

@article{qu2025mobile,
  title={Mobile edge intelligence for large language models: A contemporary survey},
  author={Qu, Guanqiao and Chen, Qiyuan and Wei, Wei and Lin, Zheng and Chen, Xianhao and Huang, Kaibin},
  journal={IEEE Communications Surveys \& Tutorials},
  year={2025},
  doi={10.1109/COMST.2025.3527641}
}

@inproceedings{kamahori2025fiddler,
  title={{Fiddler}: {CPU-GPU} orchestration for fast inference of mixture-of-experts models},
  author={Kamahori, Keisuke and Tang, Tian and Gu, Yile and Zhu, Kan and Kasikci, Baris},
  booktitle={International Conference on Learning Representations (ICLR)},
  year={2025}
}

@article{cheng2024tdx,
  title={{Intel TDX} demystified: A top-down approach},
  author={Cheng, Pau-Chen and Ozga, Wojciech and Valdez, Enriquillo and Ahmed, Salman and Gu, Zhongshu and Jamjoom, Hani and Franke, Hubertus and Bottomley, James},
  journal={ACM Computing Surveys},
  volume={56},
  number={9},
  year={2024}
}

\end{document}